\documentclass[pdflatex,sn-mathphys-num, iicol]{sn-jnl}

\usepackage{graphicx}%
\usepackage{multirow}%
\usepackage{amsmath,amssymb,amsfonts}%
\usepackage{amsthm}%
\usepackage{mathrsfs}%
\usepackage[title]{appendix}%
\usepackage{xcolor}%
\usepackage{textcomp}%
\usepackage{manyfoot}%
\usepackage{booktabs}%
\usepackage{algorithm}%
\usepackage{algorithmicx}%
\usepackage{algpseudocode}%
\usepackage{listings}%
\usepackage{siunitx}
\usepackage{subcaption}
\usepackage{siunitx}
\usepackage{tikz}
\usepackage{float}
\usepackage{dblfloatfix}

\theoremstyle{thmstyleone}%
\theoremstyle{thmstyletwo}%

\theoremstyle{thmstylethree}%

\begin{document}

\title[Article Title]{Proof of principle for a hybrid-material based calorimeter for high energy physics}


\author*[1]{\fnm{Anna} \sur{Marini}}\email{anna.marini@ge.infn.it}

\author[1]{\fnm{Marco} \sur{Battaglieri}}

\author[1,2]{\fnm{Andrea} \sur{Celentano}}

\author[2]{\fnm{Michele} \sur{Magnozzi}}

\author[1]{\fnm{Luca} \sur{Marsicano}}

\author[3]{\fnm{Paolo} \sur{Piccardo}}

\author[4,5]{\fnm{Marco} \sur{Romagnoni}}

\author[3]{\fnm{Roberto} \sur{Spotorno}}

\author[1]{\fnm{Emiliano} \sur{Tixi}}

\author[1]{\fnm{Simone} \sur{Vallarino}}

\affil[1]{\orgdiv{Istituto Nazionale di Fisica Nucleare}, \orgname{Sezione di Genova}, 
\city{Genova}, \postcode{16146}, \country{Italy}}

\affil[2]{\orgdiv{Physics Department}, \orgname{Università degli Studi di Genova}, 
\city{Genova}, \postcode{16146}, \country{Italy}}

\affil[3]{\orgdiv{Chemistry Department}, \orgname{Università degli Studi di Genova}, 
\city{Genova}, \postcode{16146}, \country{Italy}}

\affil[4]{\orgdiv{Physics and Earth Science Department}, \orgname{Università degli Studi di Ferrara}, 
\city{Ferrara}, \postcode{44122}, \country{Italy}}

\affil[5]{\orgdiv{Istituto Nazionale di Fisica Nucleare}, \orgname{Sezione di Ferrara}, 
\city{Ferrara}, \postcode{44122}, \country{Italy}}


\abstract{A hybrid scintillating material consisting of LYSO crystal fragments recovered from production and machining leftovers and embedded in a transparent epoxy matrix was investigated for calorimetric applications. A prototype calorimeter comprising a 3$\times$3 array of 20$\times$20$\times$200 mm$^3$ cells was constructed, and each cell was equipped with nine wavelength-shifting fibers coupled to a silicon photomultiplier. The prototype was characterized using cosmic rays and electron beams with energies between 40 and 450 MeV at the INFN Frascati Beam Test Facility. The relative core energy resolution improved from approximately 29\% at 40 MeV to 12\% at 450 MeV. The results demonstrate the feasibility of a calorimeter based on reused scintillating-crystal fragments embedded in a polymer matrix and provide a basis for further optimization of light collection and shower containment.}




\maketitle

\section{Introduction}\label{sec:intro}
Scintillation detectors are among the most widely used particle detection devices in modern nuclear and particle physics~\cite{Knoll:2000fj, PDG2024, Leo:302344, Grupen:2008zz}. They exploit the ability of certain materials to emit light in response to energy deposition. When coupled to a photosensor, the scintillation photons can be detected and converted into electrical pulses, which are subsequently processed electronically~\cite{Leo:302344}.

Scintillating materials commonly employed in particle detectors can be broadly divided into two main categories: organic and inorganic scintillators.

Organic scintillators generally consist of benzene-based scintillating molecules. They can be used in both liquid and solid form; in the latter case, the scintillating molecules are typically embedded in polymer matrices, as in plastic scintillators~\cite{Knoll:2000fj}. These materials are widely employed in particle physics for a variety of applications, including time-of-flight measurements~\cite{Lin_2017, WANG2020164199}, calorimetry~\cite{TAIUTI1996429, ALICE:2008sph, LHCb:2000vji, CMS, ATLASTileCal:2008zdx}, and charged-particle veto systems~\cite{PhysRevLett.131.161801, Ambrosino_2016, CORRODI2026171083}. The main advantages of organic scintillators include a high light yield, a fast response, the possibility of particle identification through pulse-shape discrimination, and flexibility in detector shape and size. Their relatively low production cost provides an additional practical advantage, particularly for extruded plastic scintillators~\cite{PLADALMAU2001482}. However, their relatively low density and large radiation length—typically several tens of centimeters for plastic scintillators~\cite{PDG2024}—would require large detector volumes to construct calorimeters made entirely of these materials. In both electromagnetic and hadronic sampling calorimeters, this limitation is overcome by alternating scintillator layers with dense passive absorbers, such as lead, iron, or tungsten. The absorbers promote shower development and containment within compact detector dimensions, while the scintillator layers sample the deposited energy~\cite{DZHELYADIN2007384, PhysRevLett.131.161801}.

Inorganic scintillators include noble-liquid scintillators, such as liquid argon and liquid xenon, which require cryogenic operating conditions, and scintillating crystals, which can operate at room temperature. The latter are extensively used both in high-energy physics, for the construction of electromagnetic calorimeters~\cite{Biino_2015, SEMENOV2009224} and, in some cases, in rare-event searches~\cite{Sabre}. Compared with plastic scintillators, scintillating crystals exhibit significantly higher densities, shorter radiation lengths (approximately 0.8--3 cm), and smaller Moli\`ere radii~\cite{Workman:2022ynf}. The production of high-quality scintillating crystals often relies on complex growth techniques, such as the Czochralski method~\cite{Czochralski}, which require high temperatures, controlled atmospheres, and long growth times. The associated costs and constraints on crystal size and shape can complicate the construction of detectors requiring large active volumes, customized geometries, or cost-effective large-scale production. 

Hybrid scintillators are materials in which a scintillating component is incorporated into a distinct host medium, rather than used as a standalone bulk material. The two components can be selected independently to combine their properties and tailor the response of the resulting material. Examples include liquid scintillators mixed with water to combine scintillation and Cherenkov light production~\cite{Huang:2025eje}, glasses doped with organic fluorescent molecules~\cite{Zhou}, and scintillating fragments dispersed in a liquid matrix~\cite{Barsuk_2024}.

In this work, we investigate a hybrid scintillating material made by embedding inorganic scintillator fragments in a polymer matrix. The aim is to combine the ease of fabrication and geometric flexibility of plastic scintillators with the high density of inorganic scintillators. It may be particularly attractive for applications requiring large active volumes or customized geometries, provided that the resulting performance meets the relevant detector requirements. Potential applications include veto systems and fully active calorimeters where the highest energy resolution is not essential.

The development of alternative scintillating media for future collider detectors provides a broader motivation for this study. Scintillating glasses have been investigated for electromagnetic calorimetry at the Electron-Ion Collider (EIC), including the barrel calorimeter of the ECCE detector concept, to balance performance and production costs~\cite{BOCK2023168464,Horn:2025hnz}. At FCC-ee, the GRAiNITA concept explores a related composite approach based on scintillating crystal grains immersed in a transparent liquid~\cite{Barsuk_2024,GRAiNITAFCC2025}. These examples motivate the investigation of composite materials, while their suitability for a given detector remains dependent on its specific requirements.

The crystal fragments used in this study are recovered from leftovers generated during the production and machining of bulk inorganic scintillators by an industrial partner~\cite{Hilger}. Their reuse provides an additional benefit, consistent with the growing emphasis on environmental sustainability in detector R\&D, reflected, for example, in the DRD1 programme on environmentally friendly gas mixtures and gas recovery systems~\cite{DRD1Proposal}.

LYSO was selected as the inorganic scintillator because of its high light yield and high density, which make it well suited to calorimetric applications. Its emission spectrum, centered around 420~nm, is also compatible with the optical transmission of many common polymer matrices. We characterized a prototype calorimeter (here referred to as ``DIANA-Cal") composed of LYSO crystal fragments embedded in an epoxy resin matrix, measuring its energy resolution, linearity, and response homogeneity as a function of the impact position.

The characterization was performed at the Beam Test Facility of the Frascati National Laboratories~\cite{Buonomo:2023pzi} (LNF), using electron beams with energies between 40 and 450~MeV. The measurements provide an initial assessment of the material's calorimetric performance and a basis for evaluating its potential applications.

The paper is organized as follows. We first introduce the hybrid material and describe its production. In Sec.~\ref{sec:CosmicRays} we report the preliminary characterization of the DIANA-Cal cells with cosmic rays. In Sec.~\ref{sec:simulation}, we present the Monte Carlo simulation of the energy deposition in the calorimeter by electron beams. In Sec.~\ref{sec:measurementsBTF} we report the data taking and the results of the characterization of the calorimeter with electron beams. Finally, in Sec.~\ref{sec:conclusions}, we discuss the results and their implications.

\section{The calorimeter}

\label{sec:detector}
The DIANA-Cal prototype is a calorimeter consisting of a \(3\times3\) matrix of hybrid scintillating cells, each measuring \(20\times20\times200~\si{mm^3}\), giving nominal active dimensions of \(60\times60\times200~\si{mm^3}\). The cells consist of LYSO crystal fragments embedded in a transparent epoxy matrix.

Scintillation light is collected by nine wavelength-shifting (WLS) 1-mm diameter fibers (from Kuraray) embedded longitudinally in each cell. At the readout end, a light guide couples the fiber bundle to a Hamamatsu S13360-6050PE silicon photomultiplier (SiPM), with 14400 pixels each having a 50~$\si{\micro\metre}$ size.
The light-guide output cross-section matches the \(6\times6~\si{mm^2}\) active area of the sensor, with optical glue providing the coupling. The WLS fibers re-emit the scintillation light in the green spectral region, where the SiPM retains good photon detection efficiency~\cite{hamamatsu_s13360}. Each cell is read out independently. The nine-cell assembly is housed in a copper frame providing mechanical support and thermal stabilization.

\subsection{Hybrid scintillating cells}
The LYSO fragments are supplied by an industrial partner as thin, plate-like pieces with approximately square faces and a lateral size of about 3~\si{mm}. The fragments were used as received, without further machining or crushing. Further size reduction was avoided to limit the number of crystal--resin interfaces encountered by scintillation light, which could degrade the optical transmission of the material.

The cells were fabricated using a dedicated polished-aluminum mold coated with a release agent to facilitate removal after polymerization. Before casting, the nine WLS fibers were positioned longitudinally in a $3\times3$ arrangement with a pitch of 5~\si{mm} and secured using an aluminum holder at one end of the mold.

\begin{figure*}[!h]
    \centering
    \includegraphics[angle=90,width=0.62\textwidth]{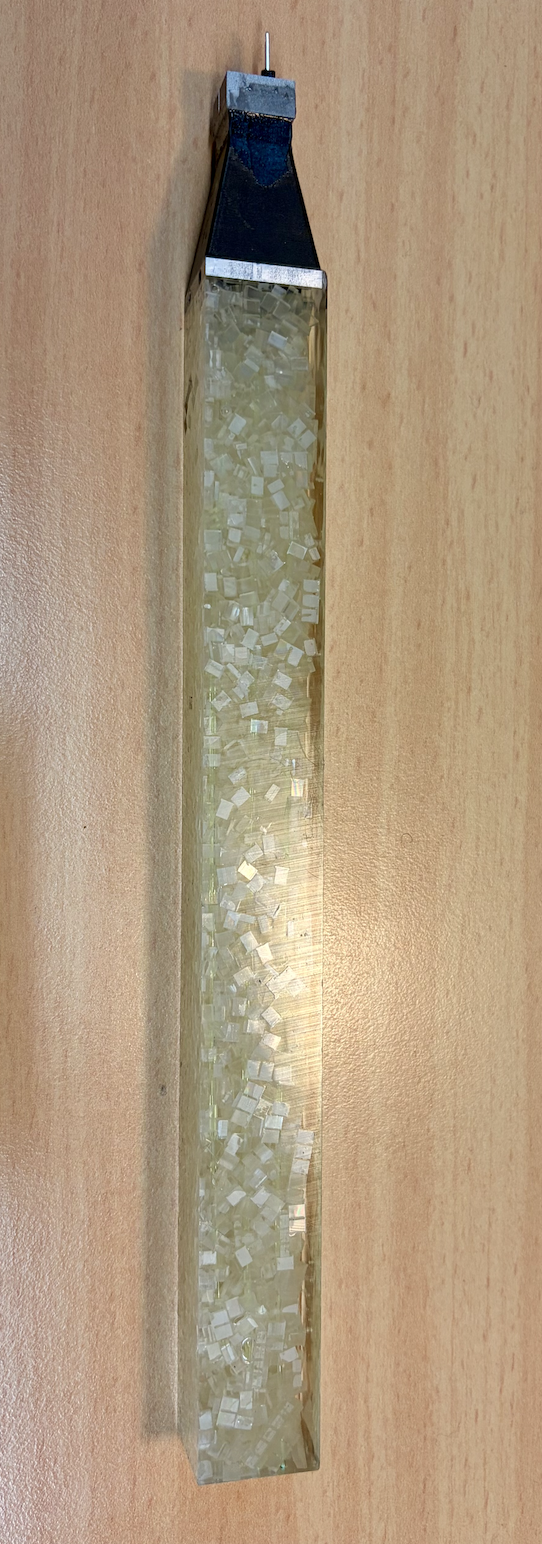}
    \hfill
    \includegraphics[width=0.2\textwidth]{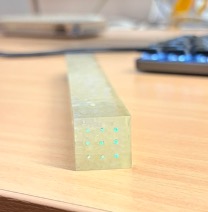}
    \caption{Hybrid scintillating cell used in the DIANA-Cal prototype.
    Left: assembled cell containing LYSO crystal fragments embedded
    in a transparent epoxy-resin matrix. Right: front view showing
    the $3\times3$ arrangement of wavelength-shifting fibers used
    for light collection.}
    \label{fig:DIANACalScint}
\end{figure*}

For each cell, 256~\si{g} of LYSO fragments were weighed, with a weighing uncertainty of approximately 1~\si{g}, and subsequently loaded into the mold. The two liquid components of the epoxy resin were then mixed and poured over the fragments, embedding both the crystals and the fibers. The resin was left to polymerize for approximately 24 hours at room temperature and atmospheric pressure. Each completed cell was individually wrapped in Tedlar foil to suppress optical cross-talk between adjacent cells. A representative DIANA-Cal cell is shown in Fig.~\ref{fig:DIANACalScint}.

The LYSO volume fraction was estimated from the measured LYSO mass, its nominal density, and the full geometric volume of the cell, including the volume occupied by the WLS fibers and any potential voids. Accounting for the weighing uncertainty and the measured cell-length variations of $\pm 2.5$~\si{mm}, the LYSO volume fraction was estimated to be $(45.1\pm0.8)\%$, where the uncertainty represents a conservative estimate based on the fabrication tolerances.

The effective radiation length $X_{0,\mathrm{eff}}$ of the composite was estimated using the mixture rule~\cite{PDG2024}, expressed in terms of volume fractions and radiation lengths in units of length:
\begin{equation}
    \frac{1}{X_{0,\mathrm{eff}}} =
    \frac{f_{\mathrm{LYSO}}}{X_{0,\mathrm{LYSO}}} +
    \frac{1-f_{\mathrm{LYSO}}}{X_{0,\mathrm{epoxy}}},
\end{equation} 
where $f_{\mathrm{LYSO}}$ is the LYSO volume fraction. The value $X_{0,\mathrm{LYSO}}=1.15\,\mathrm{cm}$ was taken from the manufacturer's specifications~\cite{Hilger}.
In the absence of the exact epoxy composition, an indicative range of $X_{0,\mathrm{epoxy}}=35$--$41\,\mathrm{cm}$ was adopted from material-budget estimates~\cite{Bermudez2015MechanicalIS,GrossBoelting2024}. 
The small WLS fiber fraction was treated as epoxy, given its comparable radiation length of approximately $42\,\mathrm{cm}$~\cite{LuxiumFibers}.

Using the nominal cell dimensions and composition, an effective radiation length of approximately $2.47\,\mathrm{cm}$ is obtained, corresponding to a longitudinal depth of about 8.1 radiation lengths. Accounting for the estimated fabrication tolerances and the correlation between the cell length and the LYSO volume fraction, the resulting uncertainty in the longitudinal depth is estimated to be approximately 0.04 radiation lengths.

\subsection{Mechanical structure and thermal control}
\begin{figure}[!h]
    \centering
    \includegraphics[width=\linewidth]{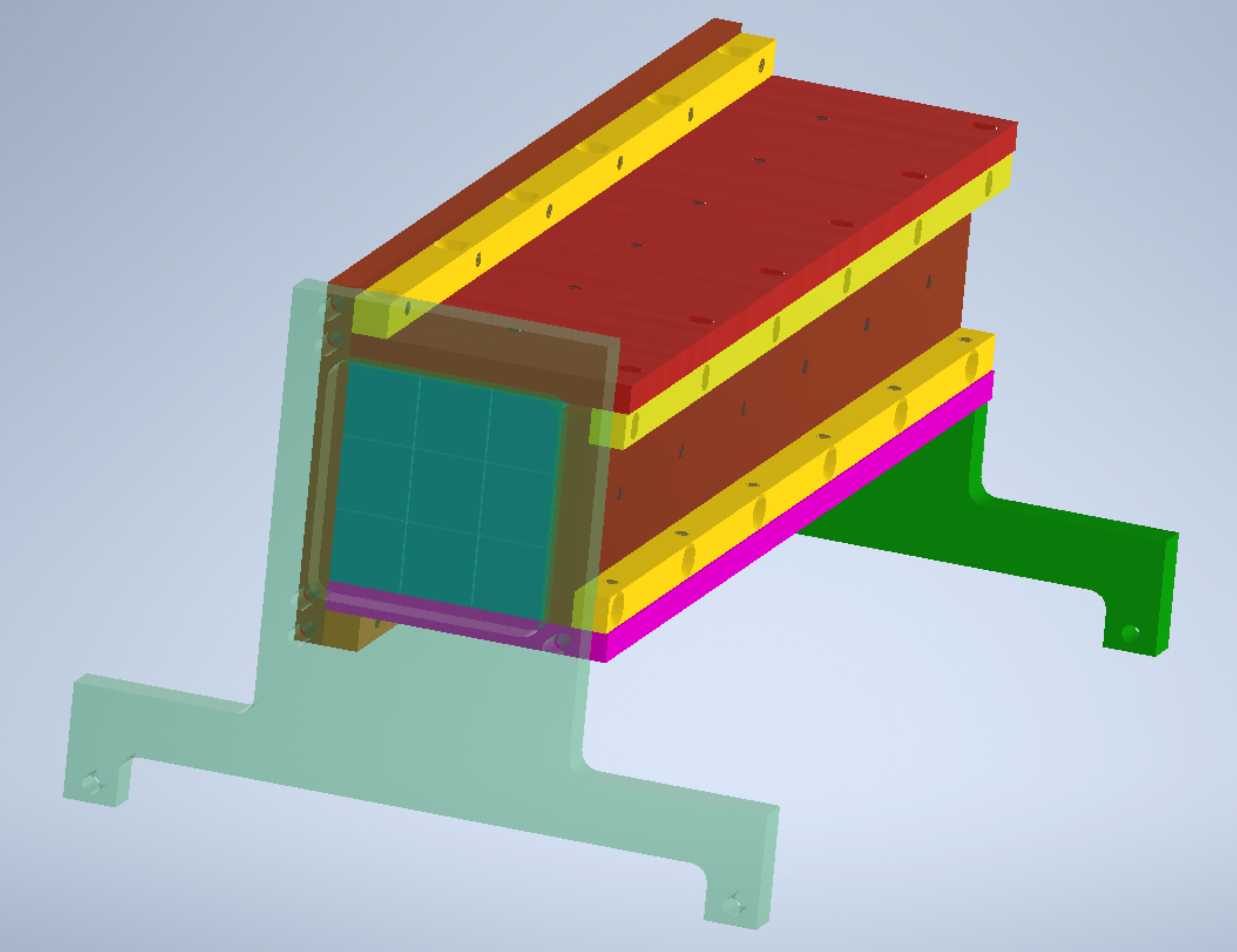}
    \caption{The DIANA-Cal mechanical assembly. hybrid-scintillator cells are inserted in the copper-based mechanical assembly, formed by four plates (brownish) kept together by copper bars (yellow). The prototype is kept in position by two aluminum supports (green).}
    \label{fig:DIANACal-CAD}
\end{figure}

A drawing of the DIANA-Cal mechanical structure is reported in Fig.~\ref{fig:DIANACal-CAD}. The design comes from the prototype realized for the POKER project~\cite{ANTONOV2024169625}.
The copper frame consists of four 8~\si{mm}-thick plates joined by screws, while two aluminum supports hold the assembly in place.
The plate in front of the crystals, traversed by the incident particles, is 2~\si{mm} thick, to minimize the amount of passive material.
The assembly is enclosed in a black plastic box to exclude ambient light. The front face consists of a 50~\si{\micro\metre}-thick Tedlar (polyvinyl fluoride, PVF) foil, to minimize the amount of passive materials in front of the DIANA-Cal cells.
The assembly was thermally insulated and connected to an external chiller circulating deionized water, operated at a set point of \(20\,^\circ\mathrm{C}\) throughout the beam test to limit temperature variations affecting the SiPM response~\cite{DINU201764}. Temperature monitoring was provided by the chiller; no additional sensors were installed on the detector.

\subsection{Readout and data acquisition}
\label{sec:daq}

The nine SiPMs were powered independently using three four-channel high-voltage regulator boards developed by INFN Genova for the BDX experiment~\cite{bdxhvreg}. Each channel employs an LT3482 DC–DC converter, with an output voltage individually adjustable through a trimmer over an approximate range of 37–80~V. In addition to the SiPM bias voltage, the boards provide the $\pm5$~V supply rails required by the front-end amplifiers.

Each SiPM was connected to a dedicated front-end board that extracted and amplified its analog signal. The final amplification stage is based on an OPA694 operational amplifier in a non-inverting configuration. The amplified signals were digitized using a 16-channel, 14-bit, 250~MS/s CAEN V1725 waveform digitizer. During the beam test, acquisition was triggered by an external signal from the accelerator timing system, synchronized with the arrival of the electron bunch.

The waveforms from all nine channels were stored for each triggered event. For each channel, the pedestal-subtracted waveform integral was used as the signal estimator and provided the input to the cell-by-cell energy calibration described in Sec.~\ref{sec:calibration},~\ref{sec:energyResponse}.

\section{Cosmic-rays characterization}
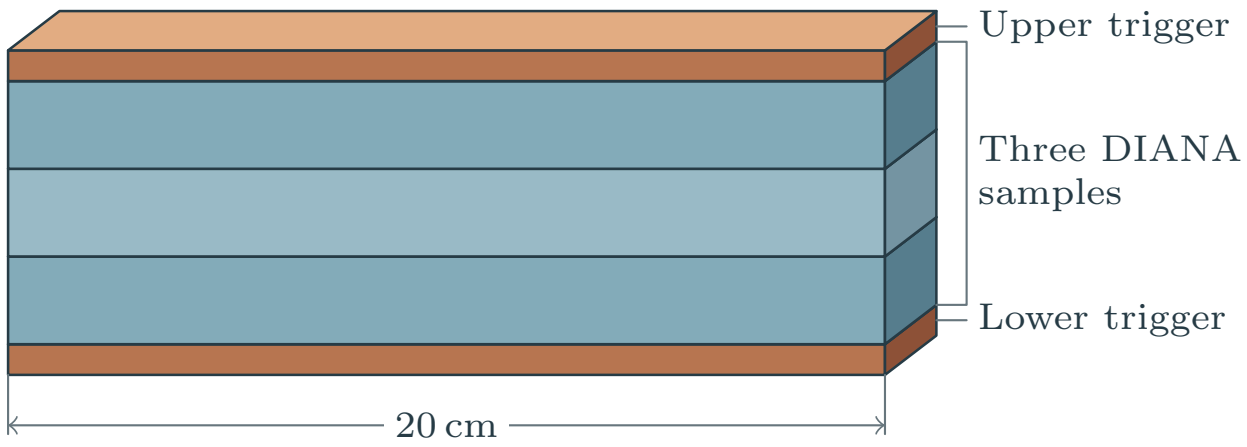
\begin{figure}[!h]
    \centering
      \begin{tikzpicture}[
        x={(0.29cm,0cm)},
        y={(0.17cm,0.13cm)},
        z={(0cm,0.29cm)},
        line join=round,
        line cap=round,
        label text/.style={font=\footnotesize, inner sep=2pt},
        guide/.style={draw=ink!70, line width=0.4pt}
      ]
        \definecolor{ink}{HTML}{263B45}
        \definecolor{cellTop}{HTML}{D5E8EC}
        \definecolor{cellFront}{HTML}{83ABB9}
        \definecolor{cellSide}{HTML}{567D8D}
        \definecolor{triggerTop}{HTML}{E2AC82}
        \definecolor{triggerFront}{HTML}{B77550}
        \definecolor{triggerSide}{HTML}{8D5137}
    
        \def\stackLayer#1#2#3#4#5{%
          \path[draw=ink, line width=0.48pt, fill=#3]
            (0,0,#1) -- (20,0,#1) -- (20,0,#2) -- (0,0,#2) -- cycle;
          \path[draw=ink, line width=0.48pt, fill=#5]
            (20,0,#1) -- (20,2,#1) -- (20,2,#2) -- (20,0,#2) -- cycle;
          \path[draw=ink, line width=0.48pt, fill=#4]
            (0,0,#2) -- (20,0,#2) -- (20,2,#2) -- (0,2,#2) -- cycle;
        }
    
        \stackLayer{-0.7}{0}{triggerFront}{triggerTop}{triggerSide}
        \stackLayer{0}{2}{cellFront}{cellTop}{cellSide}
        \stackLayer{2}{4}{cellFront!82!white}{cellTop}{cellSide!82!white}
        \stackLayer{4}{6}{cellFront}{cellTop}{cellSide}
        \stackLayer{6}{6.7}{triggerFront}{triggerTop}{triggerSide}
    
        \draw[guide] (20,2,6.35) -- ++(0.20cm,0)
          node[label text, right, text=ink] {Upper trigger};
    
        \draw[guide] (20,2,0) -- ++(0.20cm,0)
          -- ++(0,1.74cm) -- ++(-0.20cm,0);
        \path (20,2,3) ++(0.20cm,0)
          node[label text, right, text=ink, align=left]
          {Three DIANA\\samples};
    
        \draw[guide] (20,2,-0.35) -- ++(0.20cm,0)
          node[label text, right, text=ink] {Lower trigger};
    
        \draw[guide] (0,0,-0.7) -- (0,0,-2.05);
        \draw[guide] (20,0,-0.7) -- (20,0,-2.05);
        \draw[guide,<->] (0,0,-1.85) -- (20,0,-1.85)
          node[label text, midway, fill=white, text=ink] {\(20\,\mathrm{cm}\)};
  \end{tikzpicture}
    \caption{Setup for the cosmic-ray measurement of the cell-to-cell
    response uniformity. Three DIANA-Cal cells (blue) are stacked between
    two plastic scintillators (orange), which provide a coincidence trigger.}
    \label{fig:CosmicRaysFirstTest_setUp}
\end{figure}

The cell-to-cell response uniformity of DIANA-Cal was first assessed using cosmic rays. The nine cells were tested in groups of three, stacked vertically as shown in Fig.~\ref{fig:CosmicRaysFirstTest_setUp}.
Two plastic scintillators positioned above and below the stack provided
a coincidence trigger for data acquisition, selecting cosmic-ray
particles traversing the assembly.

\begin{figure*}[!h]
    \centering
    \includegraphics[width=.9\linewidth]{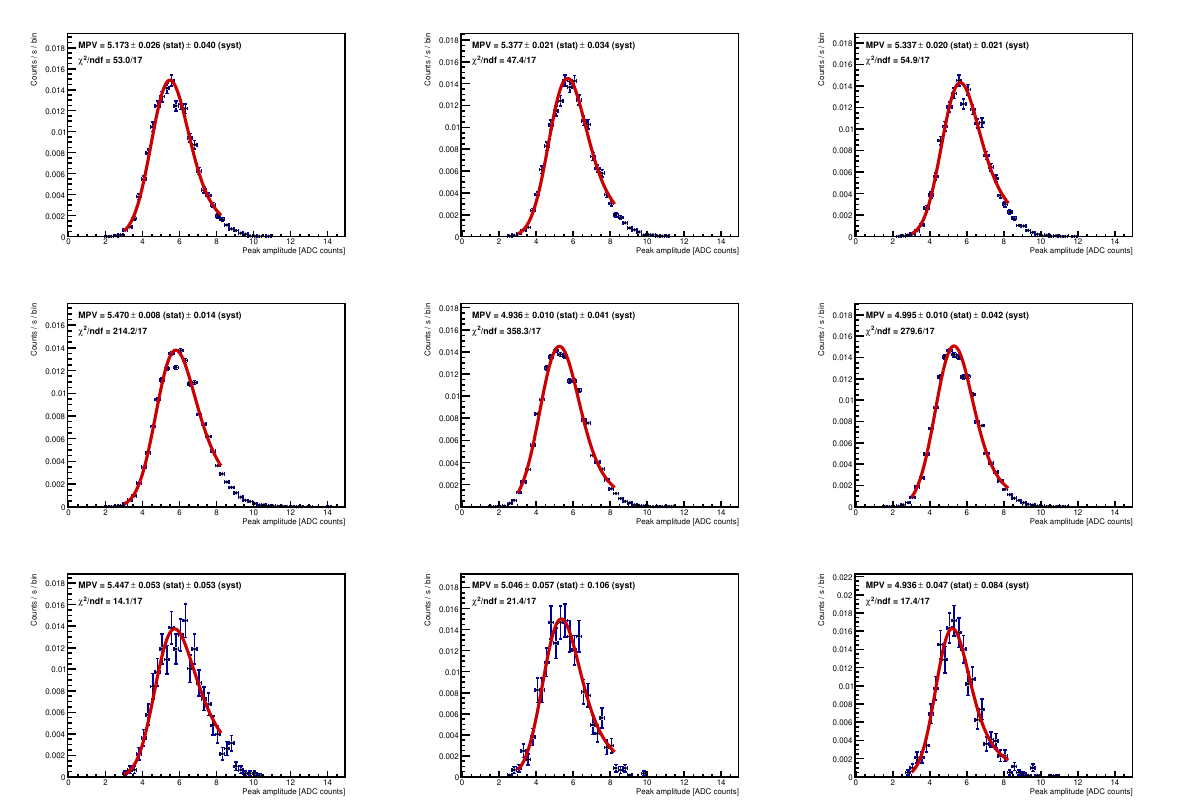}
    \caption{Cosmic-ray pulse-amplitude distributions for the nine
    DIANA-Cal cells. The black points show the measured distributions,
    and the red curves show fits with a Landau distribution convolved with a Gaussian. The shape of the spectra reported in the lower line is due to a lower accumulated statistics.}
    \label{fig:CosmicRaysFirstTest-results}
\end{figure*}

The pulse-amplitude distributions measured for the nine cells are shown
in Fig.~\ref{fig:CosmicRaysFirstTest-results}. Each distribution was fitted
with a Landau distribution convolved with a Gaussian. The most probable
value (MPV) of the Landau component was used to compare the cell responses.

\begin{figure}[!h]
    \centering
    \includegraphics[width=\linewidth]{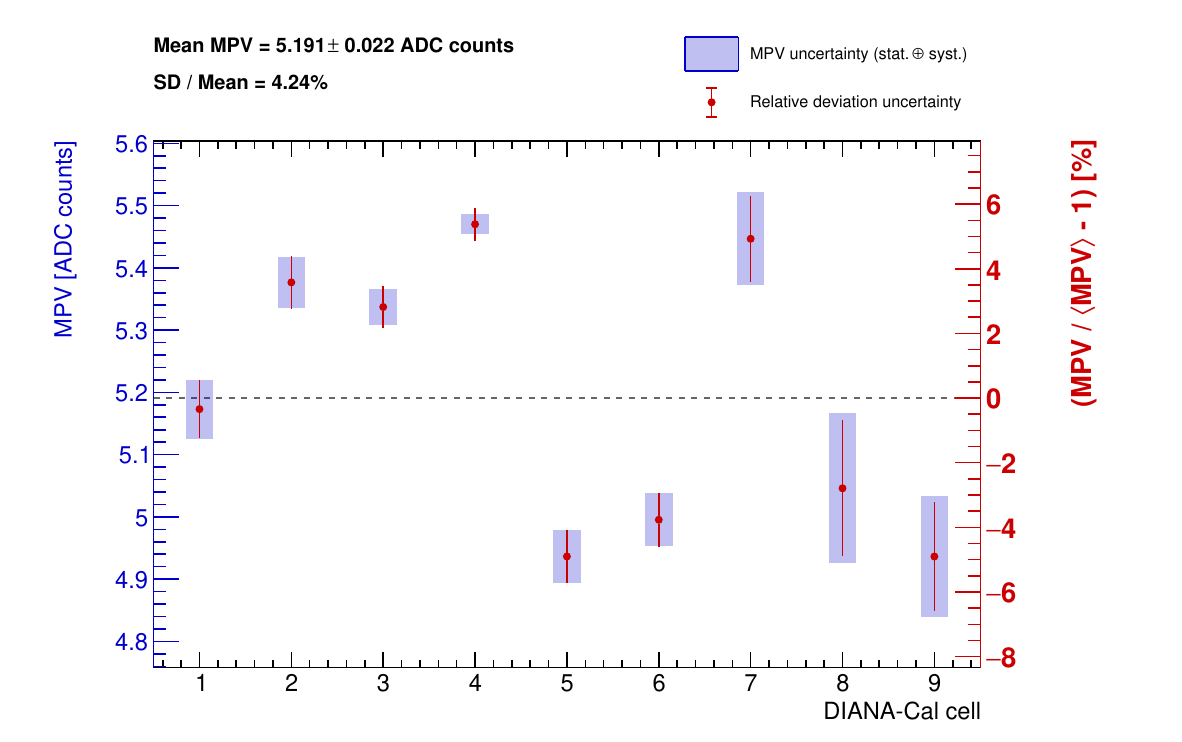}
    \caption{Fitted MPVs for the nine DIANA-Cal cells (blue) and their percentage deviations from the arithmetic mean (red). The dashed lines mark the mean MPV and zero deviation. Cells are ordered as in Fig.~\ref{fig:CosmicRaysFirstTest-results}, from left to right and top to bottom. The MPV error bars include statistical and fit-range systematic uncertainties. These uncertainties were propagated to the relative deviations assuming independent MPVs and accounting for each cell's contribution to the mean. Cells with fewer events have larger statistical uncertainties.}
    \label{fig:cosmicRaysTestUniformity}
\end{figure}

Figure~\ref{fig:cosmicRaysTestUniformity} shows the fitted MPVs and their relative deviations from the arithmetic mean. The relative standard deviation across the nine independently fabricated cells, calculated as the sample standard deviation of the MPVs divided by their arithmetic mean, was 4.24\%. The largest absolute deviation from the mean was approximately 5.4\%.

An independent charge measurement with cosmic-ray muons of one cell yielded an estimated light yield of approximately 80 photoelectron equivalents per MeV deposited in the composite. The estimate was obtained by dividing the pedestal-subtracted charge at the muon peak by the single-photoelectron charge, correcting for the different amplifier gains, and normalizing to an estimated most probable energy deposit of cosmic muons in the cell.

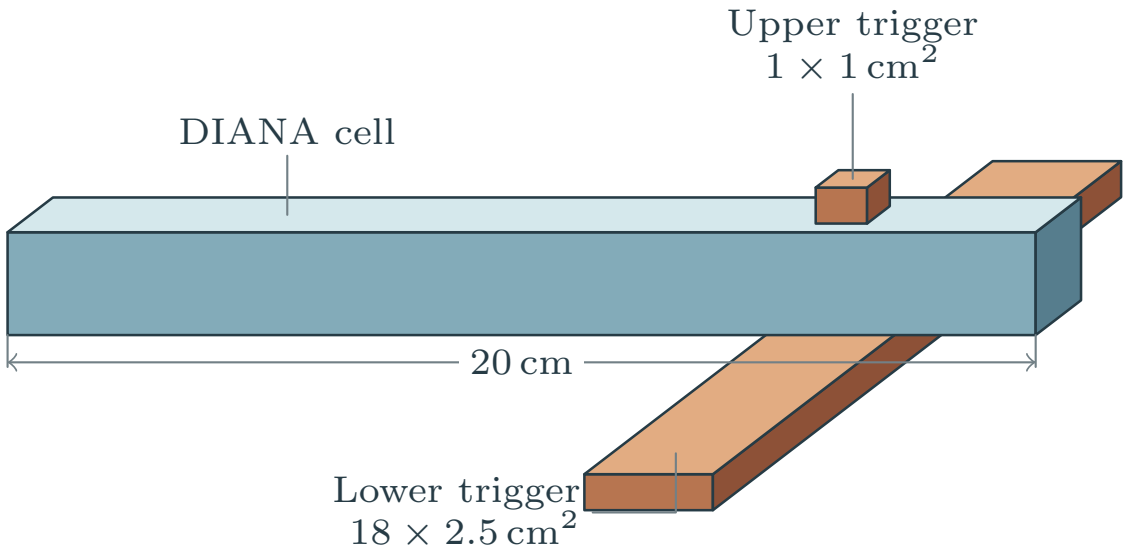
\begin{figure}[!h]
    \centering
    \begin{tikzpicture}[
    x={(0.34cm,0cm)},
    y={(0.15cm,0.115cm)},
    z={(0cm,0.34cm)},
    line join=round,
    line cap=round,
    annotation/.style={font=\footnotesize, text=ink, inner sep=2pt},
    leader/.style={draw=ink!65, line width=0.4pt},
    dimension/.style={draw=ink!65, line width=0.4pt, <->}
  ]
    \definecolor{ink}{HTML}{263B45}
    \definecolor{cellTop}{HTML}{D5E8EC}
    \definecolor{cellFront}{HTML}{83ABB9}
    \definecolor{cellSide}{HTML}{567D8D}
    \definecolor{triggerTop}{HTML}{E2AC82}
    \definecolor{triggerFront}{HTML}{B77550}
    \definecolor{triggerSide}{HTML}{8D5137}

    \def\drawBlock#1#2#3#4#5#6#7#8#9{%
      \path[draw=ink, line width=0.48pt, fill=#7]
        (#1,#3,#5) -- (#2,#3,#5) -- (#2,#3,#6) -- (#1,#3,#6) -- cycle;
      \path[draw=ink, line width=0.48pt, fill=#9]
        (#2,#3,#5) -- (#2,#4,#5) -- (#2,#4,#6) -- (#2,#3,#6) -- cycle;
      \path[draw=ink, line width=0.48pt, fill=#8]
        (#1,#3,#6) -- (#2,#3,#6) -- (#2,#4,#6) -- (#1,#4,#6) -- cycle;
    }

    \def\triggerX{16}
    \pgfmathsetmacro{\lowerLeft}{\triggerX-1.25}
    \pgfmathsetmacro{\lowerRight}{\triggerX+1.25}
    \pgfmathsetmacro{\upperLeft}{\triggerX-0.5}
    \pgfmathsetmacro{\upperRight}{\triggerX+0.5}

    \drawBlock{\lowerLeft}{\lowerRight}{-9}{9}{-0.7}{0}
      {triggerFront}{triggerTop}{triggerSide}
    \drawBlock{0}{20}{-1}{1}{0}{2}
      {cellFront}{cellTop}{cellSide}
    \drawBlock{\upperLeft}{\upperRight}{-0.5}{0.5}{2}{2.7}
      {triggerFront}{triggerTop}{triggerSide}

    \draw[leader] (5,0,2) -- (5,0,3.15)
      node[annotation, above] {DIANA cell};

    \draw[leader] (\triggerX,0,2.7) -- (\triggerX,0,4.35)
      node[annotation, above, align=center]
      {Upper trigger\\ \(1\times1\,\mathrm{cm}^{2}\)};

    \draw[leader] (\triggerX,-7.8,0) -- (\triggerX,-7.8,-1.15)
      -- ++(-0.55cm,0cm)
      node[annotation, left, align=right]
      {Lower trigger\\ \(18\times2.5\,\mathrm{cm}^{2}\)};

    \draw[leader] (0,-1,0) -- (0,-1,-0.62);
    \draw[leader] (20,-1,0) -- (20,-1,-0.62);
    \draw[dimension] (0,-1,-0.53) -- (20,-1,-0.53)
      node[annotation, midway, fill=white] {\(20\,\mathrm{cm}\)};
    \end{tikzpicture}
    \caption{Setup for the longitudinal cosmic-ray scan. The overlap of the two trigger scintillators selects cosmic-ray particles crossing a localized region of the DIANA-Cal cell. The region is moved along the cell to probe different distances from the light-guide end.}
    \label{fig:lightAttenuation_CosmicRays_setup}
\end{figure}

The longitudinal response of three DIANA-Cal cells was measured with cosmic-ray muons to determine their effective light attenuation lengths.
Each cell was scanned individually using the setup shown in Fig.~\ref{fig:lightAttenuation_CosmicRays_setup}. A coincidence between two plastic scintillators placed above and below the cell selected
muons crossing a localized region along its length. The lower scintillator was oriented transversely to the cell, and its overlap with the smaller upper scintillator defined the trigger acceptance.

Five 2.5~cm-wide longitudinal intervals between 5.0 and 17.5~cm from the light-guide end were used in the analysis. For each acquisition, the pulse-amplitude distribution was fitted with a Gaussian signal component and an exponential background. The fitted Gaussian mean, $A_{\mathrm{peak}}$, was used as the local response estimator.

The systematic uncertainty on $A_{\mathrm{peak}}$ was evaluated by varying the lower and upper boundaries of the spectral fit window and the histogram binning. The largest absolute shift from the nominal $A_{\mathrm{peak}}$ among the accepted variations was added
in quadrature to the statistical fit uncertainty.

For each cell, $A_{\mathrm{peak}}$ was plotted at the centre of the corresponding longitudinal interval. The position dependence was
described by
\begin{equation}
    A_{\mathrm{peak}}(d)
    =
    A_0 \exp(-kd),
    \qquad
    k = \frac{1}{\lambda_{\mathrm{eff}}},
    \label{eq:cosmic_light_attenuation}
\end{equation}
where $d$ is the distance from the light-guide end, $A_0$ is a cell-specific normalization, and $\lambda_{\mathrm{eff}}$ is the effective attenuation length. The model was averaged over each 2.5~cm interval assuming a uniform distribution of muon crossing positions within it. The resulting averages were fitted to the measured values using the combined vertical uncertainties.

\begin{figure}[!h]
    \centering
    \includegraphics[width=.9\linewidth]{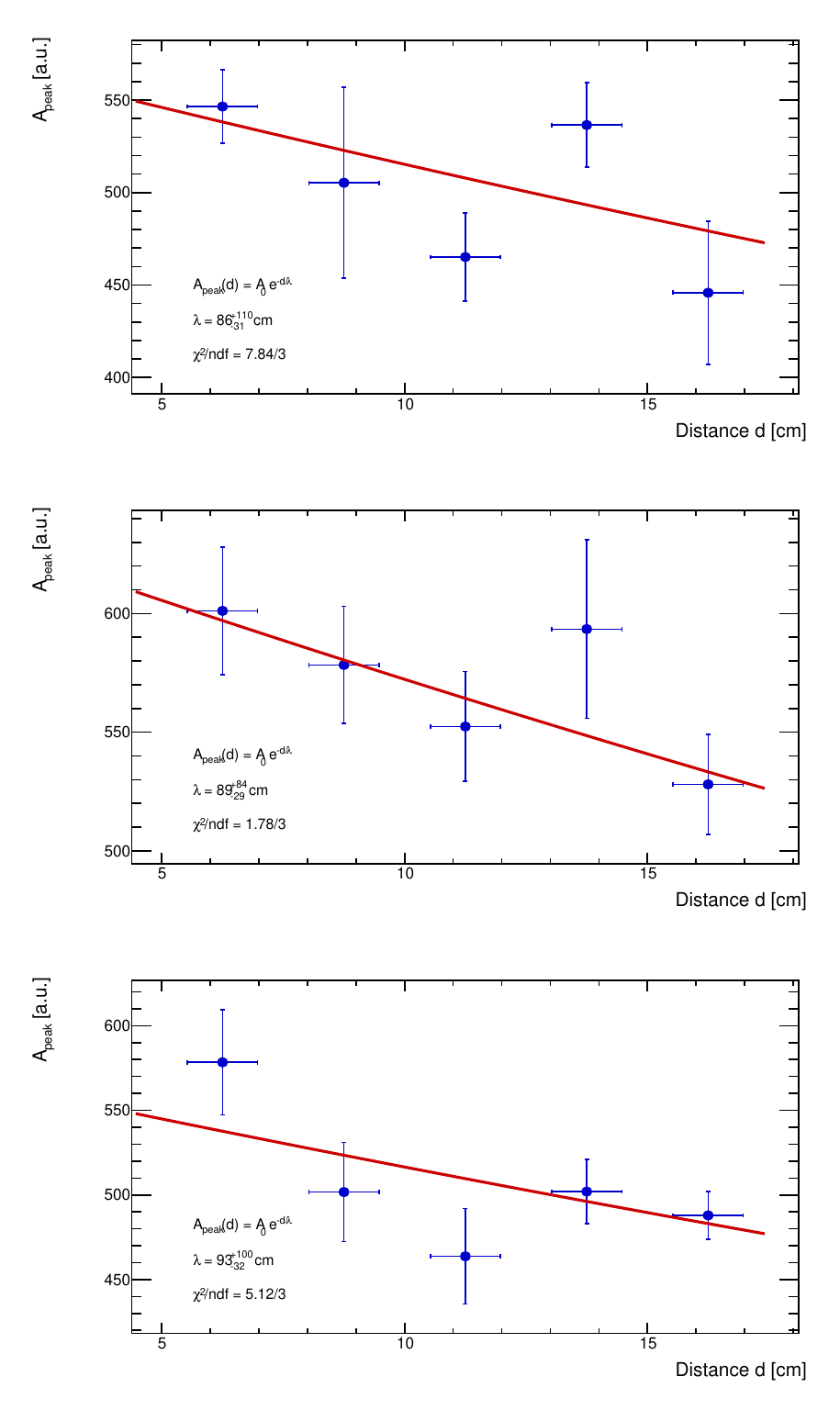}
    \caption{Longitudinal response of three DIANA-Cal cells measured
    with cosmic rays. Each point shows the fitted Gaussian mean of
    the pulse-amplitude distribution at the centre of the corresponding
    interval. The horizontal bars indicate $\pm\Delta d/\sqrt{12}$,
    the standard deviation of a uniform position distribution within
    an interval of width $\Delta d=2.5$~cm. The vertical error bars
    combine the statistical and systematic uncertainties in quadrature.
    The red curves show the fitted exponential model averaged over
    the interval width.}
    \label{fig:lightAttenuation_CosmicRays_results}
\end{figure}

The effective attenuation lengths and their uncertainties are shown in Fig.~\ref{fig:lightAttenuation_CosmicRays_results}. The uncertainty interval for $\lambda_{\mathrm{eff}}$ was obtained by transforming the endpoints of $k \pm \sigma_k$ through $\lambda_{\mathrm{eff}} = 1/k$, where $\sigma_k$ is the standard error on the fitted inverse attenuation length. This transformation produces asymmetric uncertainties, with a large upper uncertainty when $k-\sigma_k$ is close to zero. The longitudinal response was also measured with an electron beam, as described in Sec.~\ref{sec:horizontail_scan_beam}. In all three cells, the response decreases with increasing distance from the light-guide end. The central values of $\lambda_{\mathrm{eff}}$ range from 86 to 93~cm, about four to five times the cell length. Extrapolating the fitted exponentials beyond the scanned region (5.0--17.5~cm) gives an estimated response decrease of approximately 20\% over the full 20~cm cell length.\label{sec:CosmicRays}

\section{Monte Carlo simulation}\label{sec:simulation}
A Geant4-based Monte Carlo simulation was developed to reproduce the geometry of the DIANA-Cal prototype and determine the energy deposited by the incident electron beam.

The calorimeter was modeled as a \(3\times3\) matrix of cells with the same dimensions as the experimental prototype. Each cell was described as an effective homogeneous material reproducing the average composition of the hybrid scintillator, with the nominal LYSO volume fraction embedded in an epoxy matrix. 

\begin{figure}[!h]
    \centering
    \includegraphics[width=\linewidth]{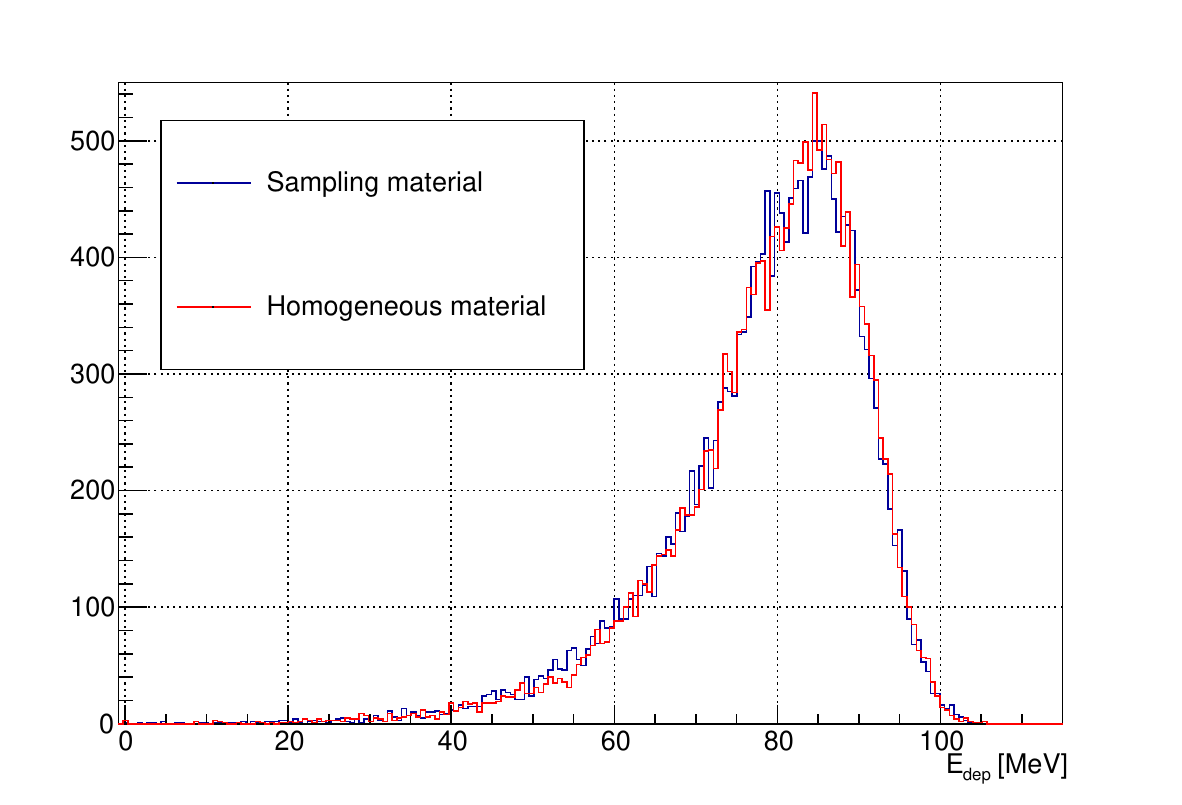}
    \caption{Comparison of the response obtained using an effective homogeneous-material model (red) and a sampling model composed of two different materials (blue). The characteristic dimensions adopted for the sampling structure reflect the typical size of the LYSO fragments used in the calorimeter. The spectra shown correspond to the total energy deposited in the calorimeter by a 100~MeV electron beam.}
    \label{fig:MC_validation}
\end{figure}

The validity of this effective-medium approximation was assessed by comparing its predictions with those obtained using a simplified sampling model consisting of alternating layers of LYSO and epoxy with the same average material composition. The two descriptions were found to provide consistent values of the average deposited energy over the investigated beam-energy range (see Fig.~\ref{fig:MC_validation}). The homogeneous model was therefore adopted throughout this work.

Electron beams with the same nominal energies as those used during the beam test were simulated. For each energy, the energy deposited in every calorimeter cell and in the full detector was recorded. The Gaussian peak positions of the simulated deposited-energy distributions provided the reference energy scale for the cell-by-cell calibration described in Sec.~\ref{sec:calibration}.

\section{Test beam at LNF}\label{sec:measurementsBTF}
\subsection{Beam-test setup}

The prototype was tested in March 2026 at the Beam Test Facility of the INFN LNF. Electron beams with nominal energies of 40, 60, 80, 100, 200, 300, 400, and 450~MeV were used.
The BTF-2 beam is delivered in approximately 10~ns pulses, with a selectable repetition rate of up to 50~Hz~\cite{Buonomo:2023pzi}.
The transverse beam profile was monitored using a FITPIX silicon pixel detector, with millimetre-scale horizontal beam widths depending on the beam energy and optics settings. The relative beam energy spread was below 1\% at 400 and 450~MeV, approximately 1\% at 300~MeV, and approximately 4--5\% below 100~MeV.

The experimental setup included:
\begin{itemize}
    \item the DIANA-Cal prototype;
    \item the front-end electronics and SiPM biasing system;
    \item a scintillating fiber-based detector (referred to as the ``upstream scintillator'') that provided an estimate of the beam-impact position with a precision of approximately 8~mm.
    Its signal was used to select events consistent with the desired beam-particle multiplicity, for example to suppress multi-electron events;
    \item a VME crate hosting the digitizer and auxiliary electronics;
    \item the external cooling system.
\end{itemize}
The detector assembly was installed on a movable table that allowed controlled translations relative to the beam axis. 

The upstream scintillator response exhibits distinct components associated with different beam-particle multiplicities. Events compatible with the single-electron component were selected by requiring the upstream scintillator signal amplitude to lie between 50 and 500 ADC counts, independently of the beam energy. This selection suppresses events containing either no beam electron or multiple electrons in the same accelerator bunch.

The beam-test program addressed three main properties of the prototype:

\begin{itemize}
    \item the reconstructed response and energy resolution as a function of beam energy;
    \item the response variation along the longitudinal direction of a cell;
    \item the response uniformity within the transverse area of the central cell.
\end{itemize}

\subsection{Cell calibration}

\begin{figure}[!h]
    \centering
    \includegraphics[width=\linewidth]{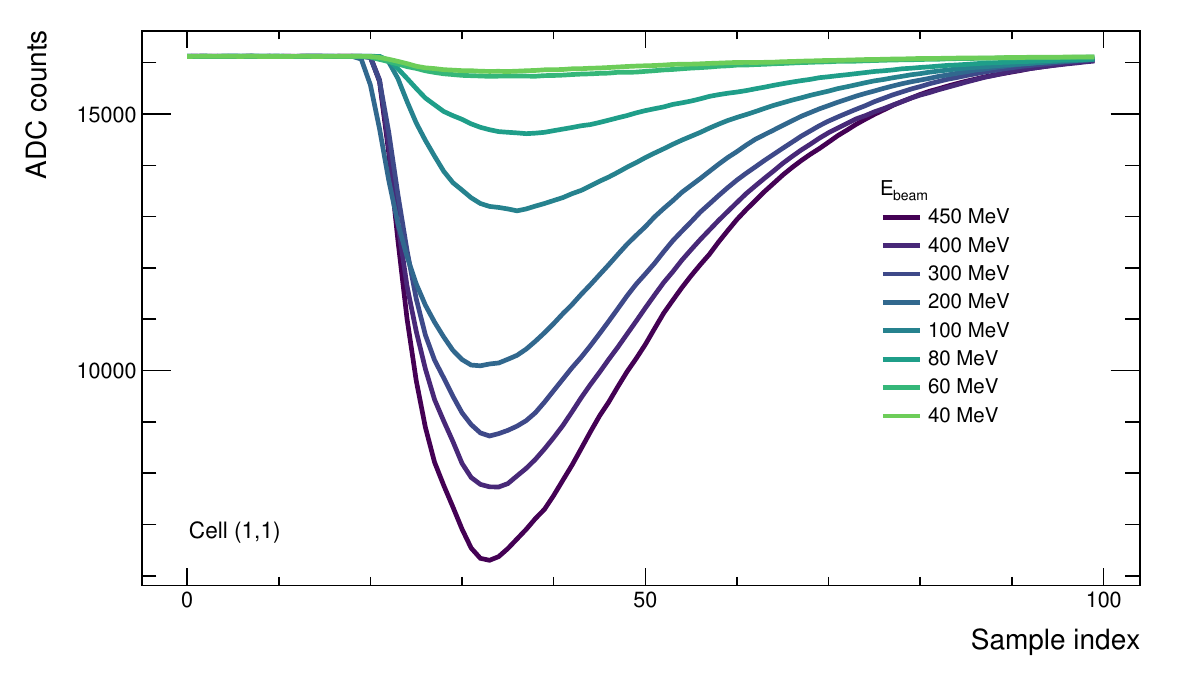}
    \caption{Typical waveforms recorded from the central DIANA-Cal cell at different electron-beam energies.}
    \label{fig:DIANACalwaveform}
\end{figure}

The response of each calorimeter cell was calibrated independently to convert the measured signal into deposited energy. The signal estimator was the pedestal-subtracted waveform integral, denoted by $Q$. Typical waveforms recorded from the central cell at different beam energies are shown in Fig.~\ref{fig:DIANACalwaveform}.

The calibration used measurements acquired with the beam directed towards each cell at nominal energies of 100, 200, 300, 400, and 450~MeV. For each cell and beam energy, the measured signal distribution and the corresponding deposited-energy distribution predicted by the Monte Carlo simulation were fitted with Gaussian functions around their respective peaks. The fitted Gaussian means were used as estimators of the peak positions.
Each calibration point therefore associates the Gaussian peak position of the simulated deposited-energy distribution with that of the measured signal distribution. The corresponding uncertainties were taken from the Gaussian fits.

A departure from linearity was observed at the highest deposited energies. The cell response was therefore described using an empirical saturation function,
\begin{equation}
Q(E)=p_0\left(1-\exp\left[-\frac{E}{p_1}\right]\right).
\label{eq:cal1}
\end{equation}
This functional form is motivated by the finite-microcell occupancy model of SiPM saturation~\cite{ROSADO201839}, which predicts an exponential approach to saturation for uniform illumination and light pulses short compared with the microcell recovery time. Assuming a light yield proportional to the deposited energy leads to the energy dependence adopted here. In the present analysis, $p_0$ and $p_1$ were treated as effective calibration parameters, rather than identified directly with microscopic SiPM properties. They represent the asymptotic signal amplitude and the characteristic energy scale of the non-linearity, respectively. At low deposited energies, the response approaches a linear dependence with slope $p_0/p_1$. 
This parametrization describes the effective response of the complete readout chain and does not separately identify the contributions of the SiPM and front-end electronics.
The illumination of the SiPM active area is expected to be non-uniform due to the discrete arrangement of the nine WLS fibers. Although this effect was not quantitatively investigated, it could contribute to the observed saturation. 

\begin{figure}[!h]
    \centering
    \includegraphics[width=\linewidth]{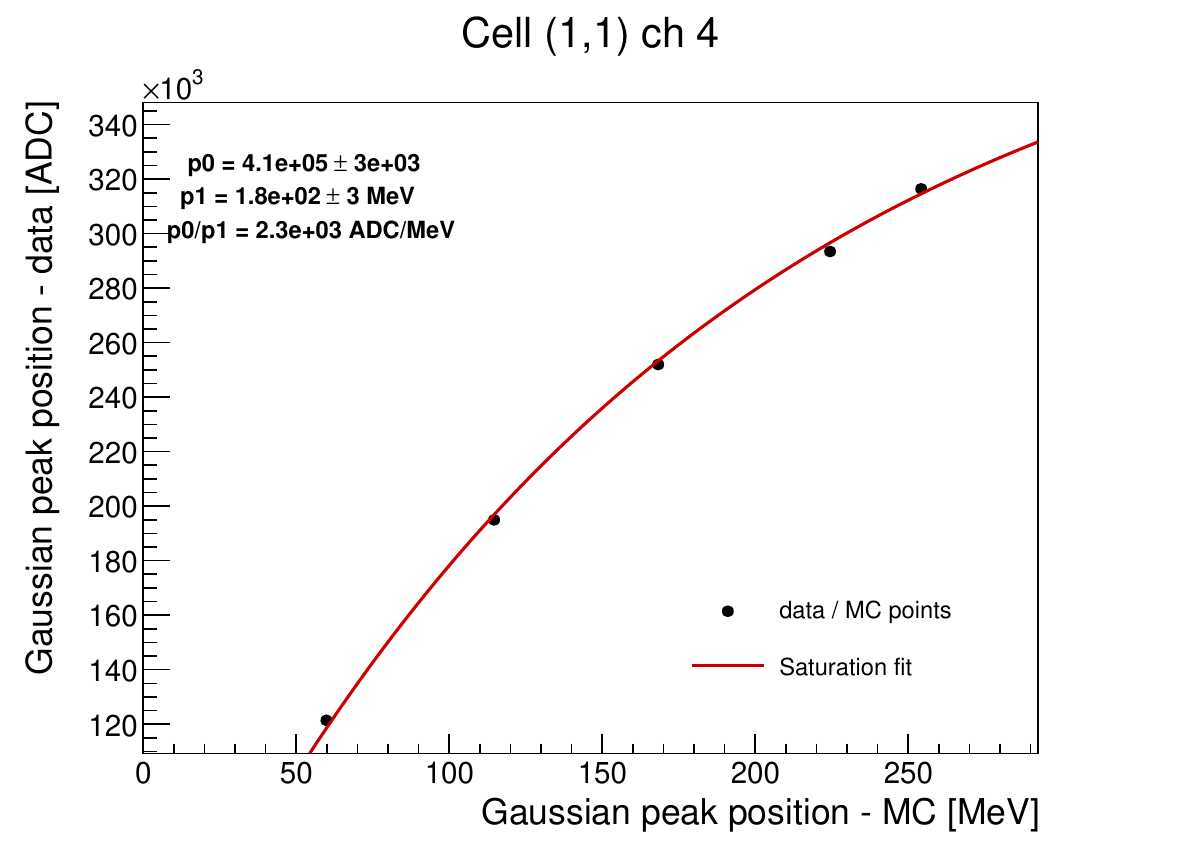}
    \caption{Calibration of the central DIANA-Cal cell. Each point associates the Gaussian peak position of the deposited-energy distribution predicted by the Monte Carlo simulation with the Gaussian peak position of the measured signal distribution at the same beam energy. The calibration uses electron beams with nominal energies between 100 and 450~MeV. Error bars, which are covered by the markers size, represent the uncertainties on the fitted peak positions. The solid curve shows the empirical saturation fit of Eq.~\eqref{eq:cal1}.}
    \label{fig:DIANACalCalibration}
\end{figure}

Fig.~\ref{fig:DIANACalCalibration} shows the calibration of the central cell as an example. The same procedure was applied independently to all nine cells.
For each event, the deposited energy in each cell was reconstructed by analytically inverting Eq.~\eqref{eq:cal1}, yielding
\begin{equation}
E(Q) = -p_1 \ln\left(1-\frac{Q}{p_0}\right),
\label{eq:calibration}
\end{equation}
which is defined for $Q<p_0$. The total reconstructed calorimeter energy was obtained by summing the contributions from the nine cells. Events with a measured charge $Q\geq p_0$ in the central cell were excluded from the subsequent analysis.

The uncertainties on the calibration parameters were propagated to the reconstructed energy. For each cell, the inverse calibration function was evaluated using the four combinations
$(p_0\pm\sigma_{p_0},\,p_1\pm\sigma_{p_1})$,
where $\sigma_{p_0}$ and $\sigma_{p_1}$ are the parameter uncertainties obtained from the calibration fit. At a given measured signal $Q$, the minimum and maximum reconstructed energies among these variations defined the lower and upper bounds of a calibration envelope.

The nominal calibration and the two envelope bounds were propagated through the subsequent analysis. For each observable, the largest absolute deviation from the nominal result was assigned as the systematic uncertainty associated with the calibration procedure.\label{sec:calibration}
\subsection{Intra-cell response uniformity}

The transverse response uniformity within a single cell was investigated using a 100~MeV electron beam directed towards the central calorimeter cell.

\begin{figure}[!h]
    \centering
      \begin{tikzpicture}[
        x=2.0mm,
        y=2.0mm,
        line cap=round,
        line join=round,
        guide/.style={draw=ink!55, line width=0.4pt},
        label text/.style={font=\footnotesize, text=ink, inner sep=2pt}
      ]
        \definecolor{ink}{HTML}{263B45}
        \definecolor{cellFace}{HTML}{EAF3F5}
        \definecolor{horizontalScan}{HTML}{A65735}
        \definecolor{verticalScan}{HTML}{276E85}
    
        \filldraw[fill=cellFace, draw=ink, line width=0.6pt]
          (-10,-10) rectangle (10,10);
    
        \draw[horizontalScan!50, line width=0.4pt] (-10,0) -- (10,0);
        \draw[verticalScan!50, line width=0.4pt] (0,-10) -- (0,10);
    
        \foreach \i in {-9,...,-1,1,2,...,9} {
          \fill[horizontalScan] ({10*\i/9},0) circle[radius=1.45pt];
          \fill[verticalScan] (0,{10*\i/9}) circle[radius=1.45pt];
        }
        \filldraw[fill=white, draw=ink, line width=0.65pt]
          (0,0) circle[radius=1.8pt];
    
        \draw[guide] (-10,-10.5) -- (-10,-12.8);
        \draw[guide] ( 10,-10.5) -- ( 10,-12.8);
        \draw[guide,<->] (-10,-12.3) -- (10,-12.3)
          node[label text, midway, fill=white] {\(20\,\mathrm{mm}\)};
    
        \draw[guide] (-10.5,-10) -- (-12.8,-10);
        \draw[guide] (-10.5, 10) -- (-12.8, 10);
        \draw[guide,<->] (-12.3,-10) -- (-12.3,10)
          node[label text, midway, rotate=90, fill=white] {\(20\,\mathrm{mm}\)};
    
        \fill[horizontalScan] (-9.7,12.3) circle[radius=1.45pt];
        \node[label text, right] at (-9.1,12.3) {Horizontal scan};
        \fill[verticalScan] (2.6,12.3) circle[radius=1.45pt];
        \node[label text, right] at (3.2,12.3) {Vertical scan};
      \end{tikzpicture}
    \caption{Schematic representation of the position scan performed across the central DIANA-Cal cell. The beam-impact position was varied independently along the horizontal and vertical directions around the nominal cell centre.}
    \label{fig:CentralCellScan-scheme}
\end{figure}
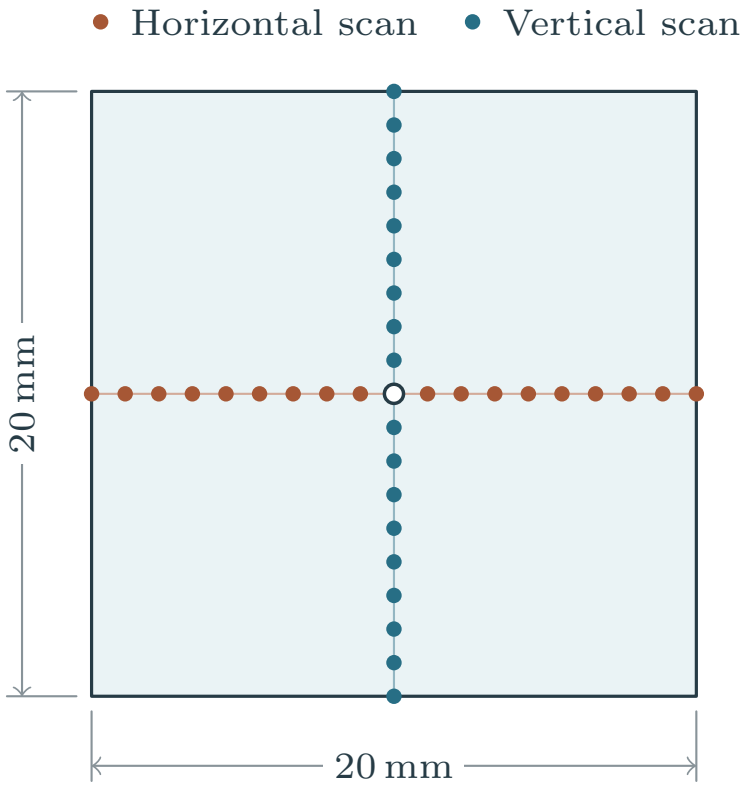

Starting from the nominal centre of the cell, the detector was translated in 1~mm steps along the horizontal and vertical directions. The scan origin was defined using the beam-based alignment procedure described in Sec.~\ref{sec:energyResponse}. One data run was acquired for each scan position. A schematic representation of the scan is shown in Fig.~\ref{fig:CentralCellScan-scheme}.

For each position, the total reconstructed-energy distribution was fitted with a Gaussian function, and the fitted mean \(\mu(x)\) was used as the response estimator.

The relative response variation was calculated with respect to the nominal central position:

\begin{equation}
\Delta R(x) = \frac{\mu(x)-\mu(0)}{\mu(0)}.
\label{eq:relative-uniformity}
\end{equation}

\begin{figure}[!h]
    \centering
    \includegraphics[width=\linewidth]{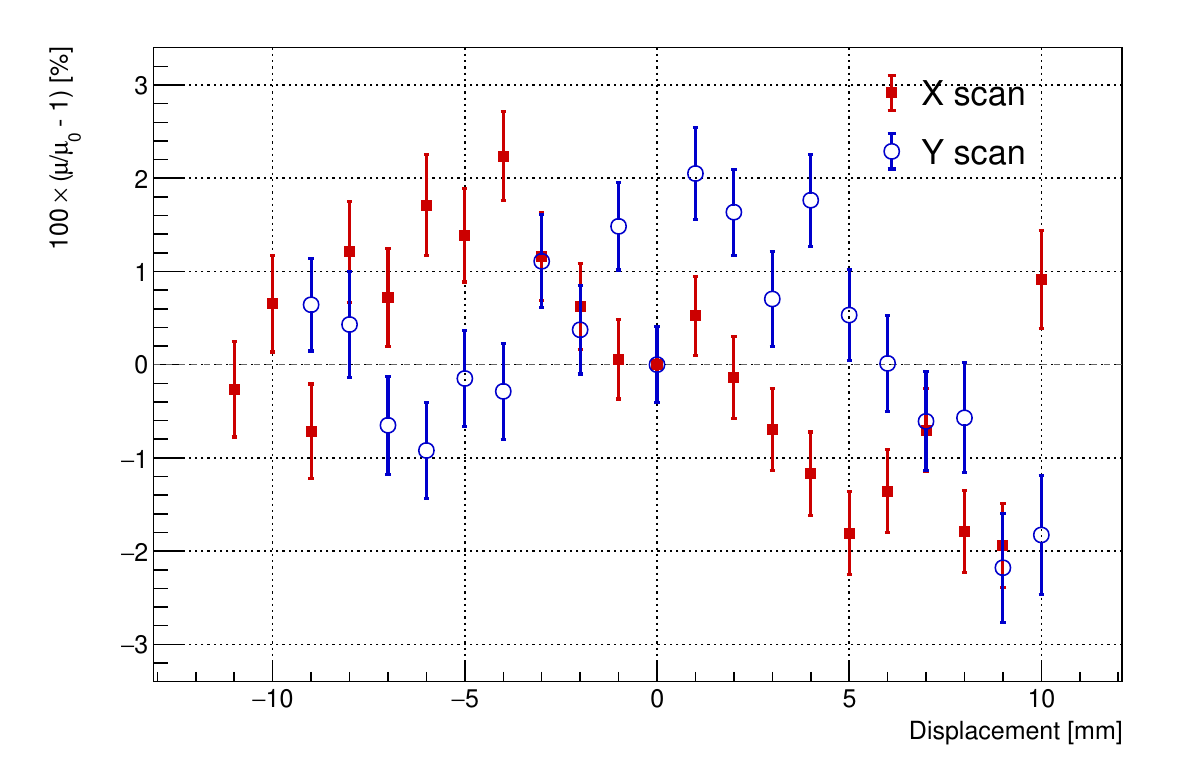}
    \caption{Position scan of the central DIANA-Cal cell using a 100~MeV electron beam. Both distributions show the corresponding relative variations with respect to the response measured at the nominal cell-centre position during a vertical (blue plot) and horizontal (red plot) scan of the central cell.}
    \label{fig:CentralCellScan}
\end{figure}

The measured means and relative variations are shown in Fig.~\ref{fig:CentralCellScan}.

The response variations remain within approximately \(\pm2.5\%\) of the value measured at the nominal central position along both scan directions. The overall peak-to-peak variation is approximately 4\%.

The observed response profile is not perfectly symmetric around the nominal scan origin. This behaviour may arise from a residual offset between the nominal beam position and the effective geometrical centre of the cell. Local differences in the distribution of the LYSO fragments, fiber placement, optical coupling, and shower leakage may also contribute.

Within the spatial resolution and step size of the measurement, no localized region of pronounced response loss was observed in the scanned central area. The result indicates that the distributed wavelength-shifting-fiber readout provides a reasonably uniform response across the transverse cell surface.

\subsection{Energy response}\label{sec:energyResponse}

The performance of DIANA-Cal was evaluated using electron beams with nominal energies of 40, 60, 80, 100, 200, 300, 400, and 450~MeV. The calorimeter was initially positioned using the laser alignment system available at the BTF. The alignment was subsequently refined with the electron beam by translating the detector horizontally and vertically while monitoring the energy deposited in the neighbouring cells relative to that in the central cell. The nominal central position was identified by balancing the relative responses of the left and right cells and, independently, of the upper and lower cells. 

For each beam energy, the total reconstructed-energy distribution was obtained by summing the calibrated contributions from the nine calorimeter cells. The detector response was extracted from a Gaussian fit to the core of the first signal peak, associated with single-electron events. The fit interval was chosen separately for each beam energy to limit the influence of non-Gaussian tails and higher-energy structures associated with residual multi-electron contributions.

The fitted Gaussian mean $\mu$ was used as the estimator of the detector response, while the relative core energy resolution was defined as $\sigma/\mu$, where $\sigma$ is the fitted Gaussian width.

The sensitivity of these quantities to the choice of fit interval was evaluated by repeating the fits over variations of the nominal range. The spread of the resulting values was assigned as the systematic uncertainty associated with the fit-range choice. This contribution was evaluated separately from the calibration uncertainty described in the preceding cell-calibration subsection.

\begin{figure*}[!h]
    \centering
    \includegraphics[width=.9\linewidth]{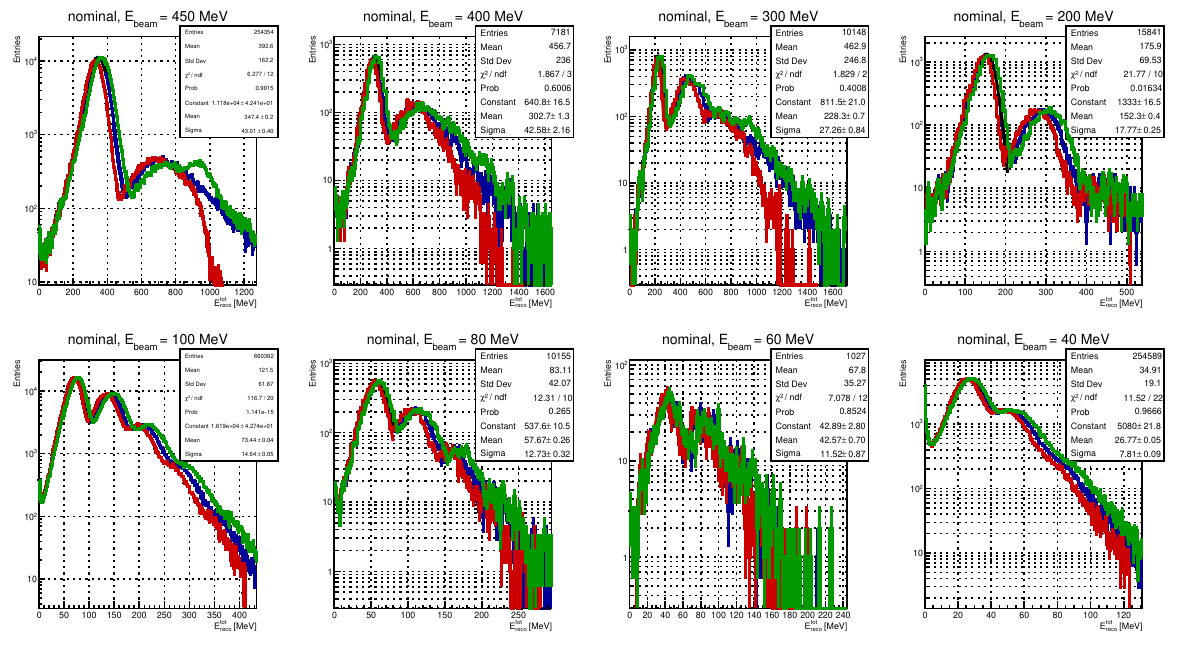}
    \caption{Total reconstructed-energy distributions measured with DIANA-Cal for electron beams with nominal energies between 40 and 450~MeV. The blue distributions were obtained using the nominal cell calibrations; the red and green distributions were obtained using the two bounds of the calibration envelope. Gaussian fits to the single-electron peak were used to extract the detector response and core energy resolution. Residual multi-electron contributions are visible at higher reconstructed energies, particularly in runs acquired with higher beam-particle multiplicity settings.}
    \label{fig:DIANA-Cal_scan}
\end{figure*}

Fig.~\ref{fig:DIANA-Cal_scan} shows the total reconstructed-energy distributions obtained with the nominal calibration and with the lower and upper bounds of the calibration envelope. These alternative reconstructions illustrate the effect of the calibration uncertainty on the measured spectra.
\subsubsection{Linearity}

\begin{figure}[!h]
    \centering
    \includegraphics[width=\linewidth]{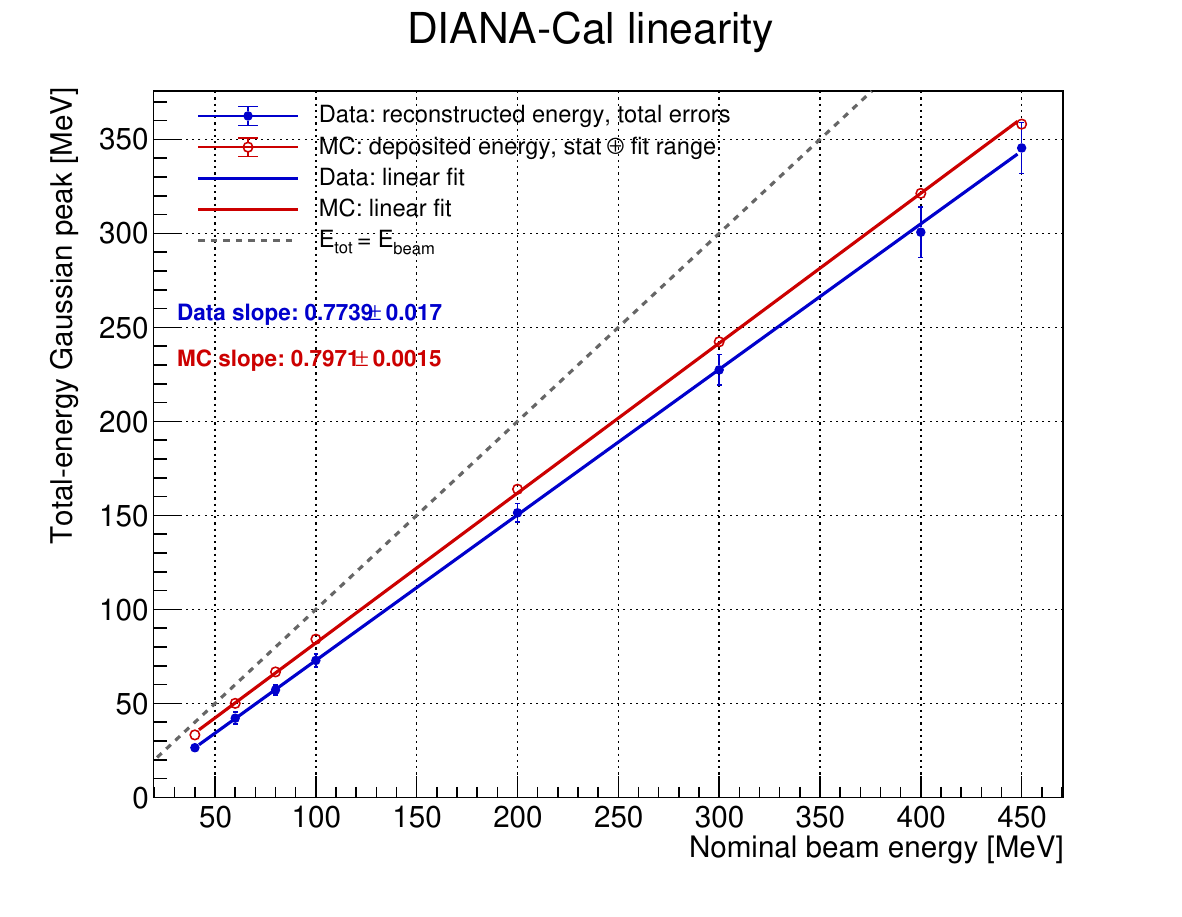}
    \caption{Mean reconstructed energy as a function of the electron-beam energy for data (blue) and MC (red). Horizontal error bars, which are covered by the markers, represent the beam spread, while vertical error bars include the statistical and systematic uncertainties described in Sec.~\ref{sec:calibration}. The solid lines show the result of a linear fit, both for data and MC. The dashed line shows the ideal diagonal trend, corresponding to $E_{dep} == E_{beam}$. The slope of the Monte Carlo prediction indicates an effective shower containment of approximately 80\%, while the reconstructed data exhibit a compatible energy dependence.}
    \label{fig:DIANA-Linearity}
\end{figure}

The reconstructed detector response is shown as a function of the beam energy in Fig.~\ref{fig:DIANA-Linearity}.

The response is well described by a linear dependence over the investigated energy range. Notably, the measurements at 40, 60, and 80 MeV were not included in the cell calibration procedure and therefore provide an independent test of its extrapolation towards lower energies. As expected for a compact prototype, the reconstructed energy is systematically lower than the incident beam energy due to incomplete electromagnetic shower containment. The observed linearity demonstrates that the detector provides a stable calorimetric response throughout the explored energy range.

\subsubsection{Energy resolution}
\begin{figure}[!h]
    \centering
    \includegraphics[width=\linewidth]{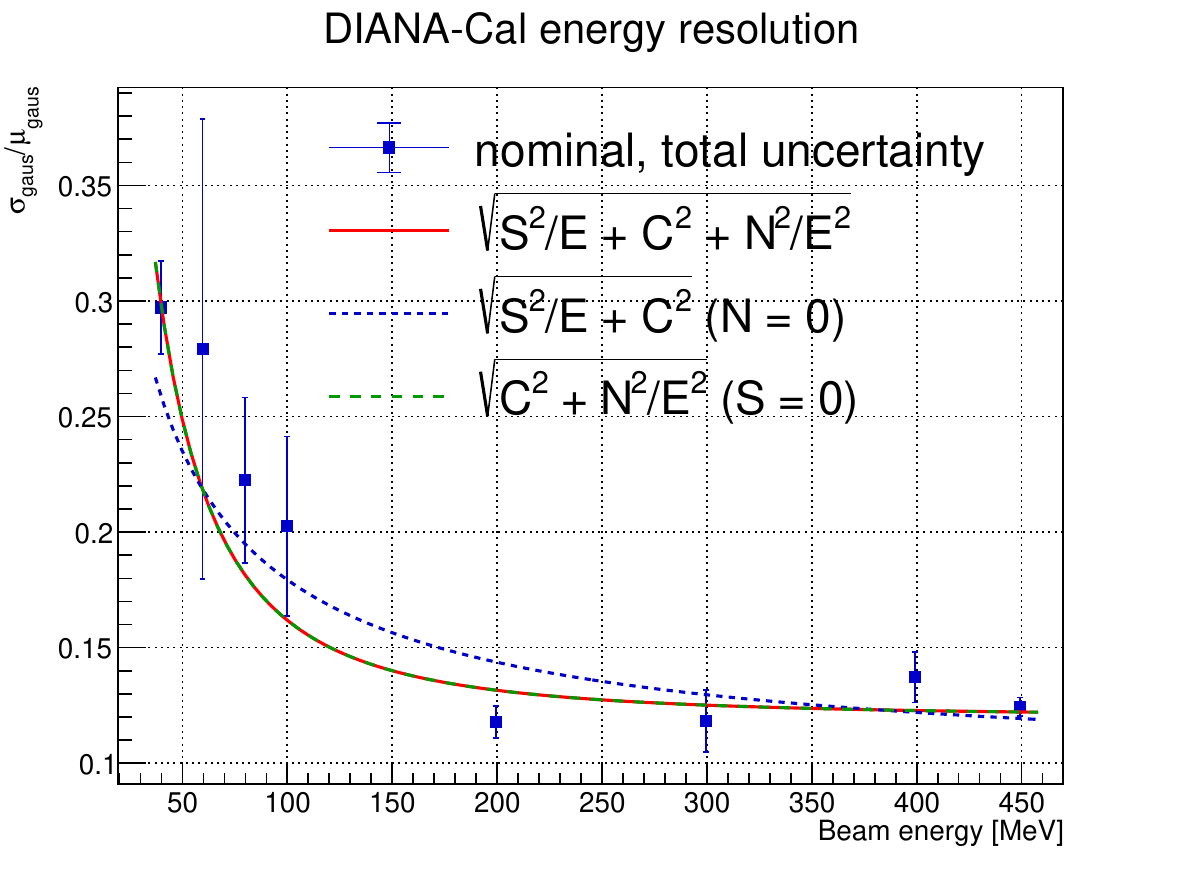}
    \caption{Relative core energy resolution of DIANA-Cal as a function of the electron-beam energy. The horizontal error bars represent the uncertainty on the mean beam energy and are covered by the markers. The vertical error bars include statistical, fit-range, and calibration uncertainties. The solid red curve shows the fit with all three parameters free. The dotted blue and dashed green curves show the fits with $N=0$ and $S=0$, respectively. The red and green curves nearly overlap.}
    \label{fig:DIANA-Cal-resolution}
\end{figure}

The core energy resolution was determined as $\sigma_{\mathrm{gaus}}/\mu_{\mathrm{gaus}}$ from Gaussian fits to the central region of the reconstructed-energy distributions shown in Fig.~\ref{fig:DIANA-Cal_scan}. As shown in Fig.~\ref{fig:DIANA-Cal-resolution}, the measured resolution improved from about 30\% at 40~MeV to about 12\% at 450~MeV.

The energy dependence of the core resolution was fitted using the standard calorimetric parametrization
\begin{equation}
\frac{\sigma_E}{E}
=
\sqrt{\frac{S^2}{E}+C^2+\frac{N^2}{E^2}},
\label{eq:resolution-parametrization}
\end{equation}
where $E$ is the electron-beam energy and $S$, $C$, and $N$ are the stochastic, constant, and noise terms, respectively. Three fits were performed on the same data points. Fixing $N=0$ gave $S=(1.52\pm0.12)\,\sqrt{\mathrm{MeV}}$ and $C=(9.55\pm0.69)\%$, with a fitted resolution of 11.9\% at 450~MeV. This fit reproduced the measured energy dependence less well over the full range.
The fit with all three parameters free and the fit with $S=0$ gave nearly identical curves, both yielding a resolution of 12.2\% at 450~MeV. Since $S$ was poorly constrained in the full fit, the $S=0$ parametrization was adopted as an empirical description of the data, yielding $C=(11.97\pm0.35)\%$ and $N=(10.89\pm0.83)$~MeV.

The light yield estimated from cosmic-ray data, approximately 80 photoelectron equivalents per MeV deposited in the composite, corresponds to an ideal Poisson contribution of about $0.11\,\sqrt{\mathrm{MeV}}$ to the stochastic coefficient when expressed in terms of deposited energy. This gives a reference scale for the larger effective coefficient obtained in the fit with $N=0$, which uses the incident beam energy. In the LYSO--epoxy composite, the fraction of energy deposited in the scintillating LYSO fragments may vary from event to event even at fixed total deposited energy. Such fluctuations are analogous to those in sampling calorimeters and may contribute to the energy resolution~\cite{PDG2024}. The agreement between the full fit and the fit with $S=0$ indicates that the present data do not separately constrain the stochastic contribution. A possible direction for future work is to test whether reducing the LYSO fragment size at a fixed crystal volume fraction reduces event-to-event fluctuations in the calorimeter response.

The core resolution measured at 450~MeV is of the same order as
the sub-GeV energy resolutions reported for electromagnetic
sampling calorimeters such as the ALICE EMCal and the KLOE
calorimeter~\cite{ALICE:2008sph,Adinolfi:2002zx}.

\subsubsection{Longitudinal response uniformity}\label{sec:horizontail_scan_beam}

The response variation along the cell length was investigated by rotating the calorimeter by \(90^\circ\) with respect to its nominal orientation. In this configuration, the beam entered the detector through the lateral surface of one cell rather than through its front face.

A horizontal scan was performed by translating the calorimeter in steps of approximately 1~cm along the longitudinal direction of the cell. Measurements were acquired with a 400 MeV electron beam.

\begin{figure*}[!h]
    \centering
    \includegraphics[width=.44\linewidth]{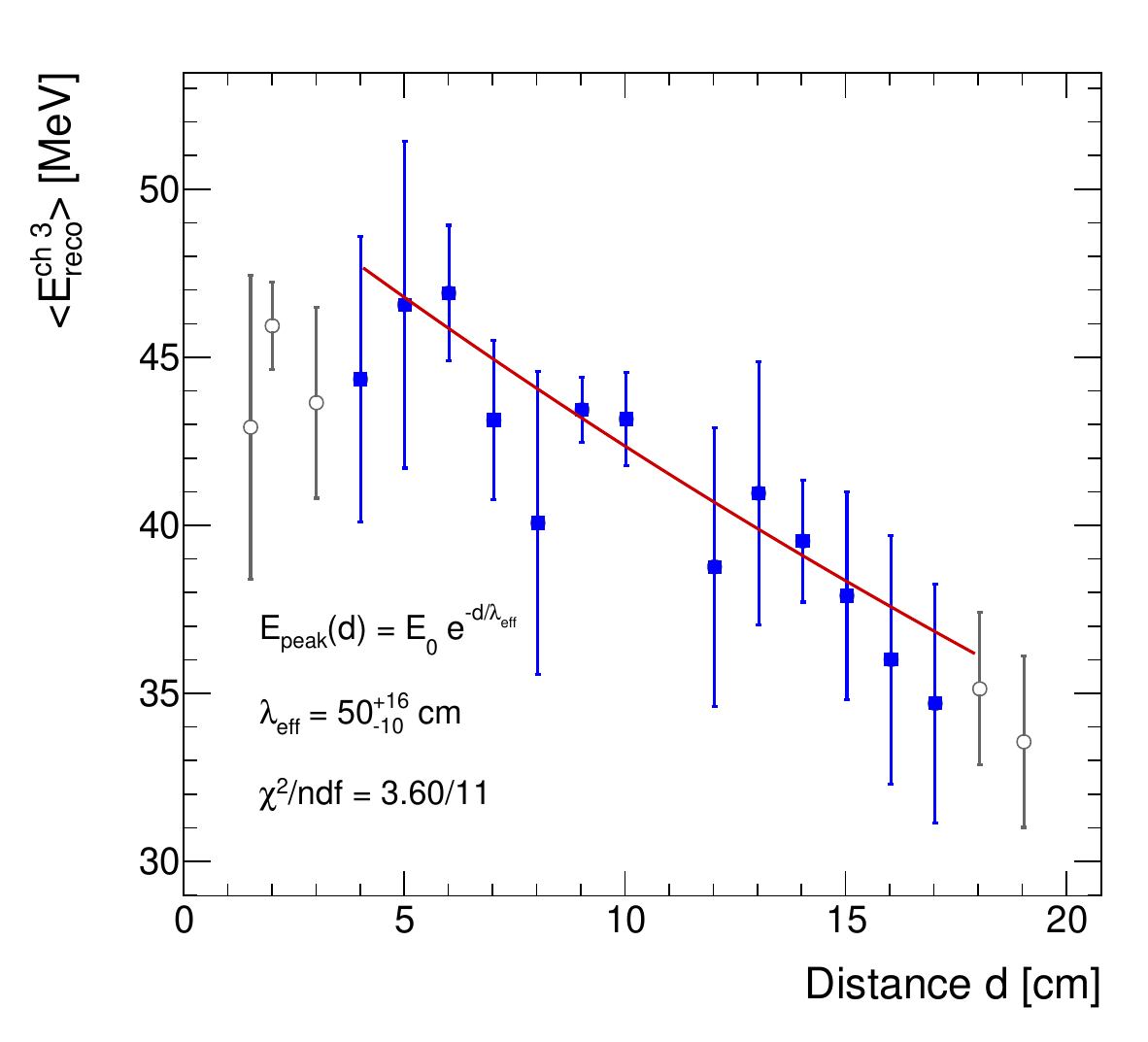}
    \includegraphics[width=.44\linewidth]{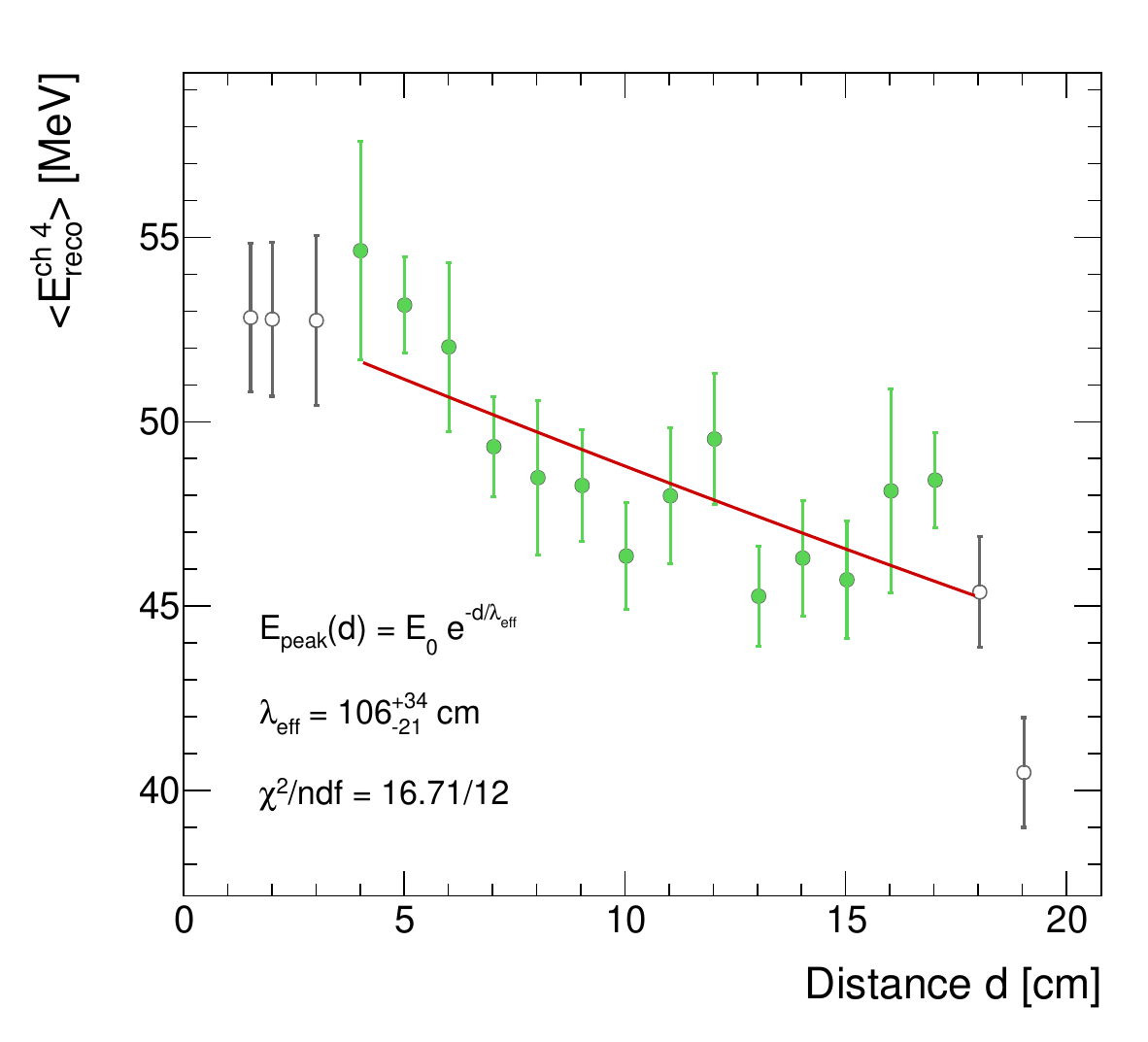}
    \caption{Longitudinal response measured with 400~MeV electrons on two DIANA-Cal cells, expressed as a function of the distance coordinate increasing away from the photosensor. Filled markers identify the points included in the exponential fits, corresponding to \(4 \leq d \leq 18\)~cm; open markers show the remaining valid measurements. Vertical error bars combine statistical and spectral fit-range systematic uncertainties in quadrature. The curves represent the fitted exponential response, and the extracted effective attenuation lengths are reported in each panel.}
    \label{fig:DIANA-Cal-horizontal-attenuation}
\end{figure*}

At each position, the reconstructed-energy distribution was fitted with a Gaussian function, and the fitted mean was used as the response estimator. The results are shown in Fig.~\ref{fig:DIANA-Cal-horizontal-attenuation}. The only selection applied to the events was done with the plastic scintillator placed in front of the calorimeter, requiring an energy deposition into the scintillator compatible with a ``single-electron" multiplicity. 
The first scan points correspond to positions at which the electron beam was outside, or only partially intercepted, the active detector volume. These positions exhibit a correspondingly reduced response. Within the active volume, the reconstructed response increases towards the photosensor side, consistently with a longitudinal dependence of the light-collection efficiency.

To quantify this dependence, the response was fitted in the central region of the scan, excluding positions most visibly affected by detector-edge effects.

The position dependence was described by
\begin{equation}
    E_{\mathrm{peak}}(d)
    =
    E_0 \exp\left(-\frac{d}{\lambda_{\mathrm{eff}}}\right),
    \label{eq:beam_effective_attenuation}
\end{equation}
where \(E_{\mathrm{peak}}\) denotes the Gaussian mean of the reconstructed-energy distribution and \(\lambda_{\mathrm{eff}}\) is the effective attenuation length.

As in the cosmic-ray analysis, the sensitivity of the response estimator to the spectral fit range was assessed by varying the lower and upper boundaries independently. Each boundary was shifted by \(\pm10\%\) of the nominal fit-window width, yielding nine combinations including the nominal range. The largest absolute shift of the Gaussian mean was assigned as a fit-range systematic uncertainty and added in quadrature to the statistical uncertainty. These combined uncertainties were used in the longitudinal-response fits, treating different acquisitions as independent.

The fitted effective attenuation lengths are
\begin{align}
    \lambda_{\mathrm{eff}}(\mathrm{cell~3})
    &= 50^{+16}_{-10}~\mathrm{cm},\\
    \lambda_{\mathrm{eff}}(\mathrm{cell~4})
    &= 106^{+34}_{-21}~\mathrm{cm},
\end{align}
The asymmetric uncertainties arise from transforming the symmetric uncertainty interval of the fitted inverse attenuation length. The results are shown in Fig.~\ref{fig:DIANA-Cal-horizontal-attenuation}.

The effective attenuation lengths obtained for both cells are consistent, within uncertainties, with the cosmic-ray result reported in Sec.~\ref{sec:CosmicRays}. This agreement suggests a common longitudinal light-collection dependence across the measurements.

The beam-test results indicate that this hybrid scintillator is a viable active medium for fully active electromagnetic calorimeters and support its use in the development of full-scale detectors.

\section{Discussion}\label{sec:conclusions}
The beam tests demonstrate the feasibility of electromagnetic calorimetry with a hybrid scintillator composed of LYSO fragments embedded in an epoxy matrix. The prototype was successfully calibrated and exhibited a linear response to electrons over the full investigated energy range from 40 to 450~MeV.

The non-linear cell-by-cell calibration accounts for saturation in the SiPM-based readout chain. The resulting linearity shows that a consistent calorimetric energy scale can be established for the heterogeneous scintillator using an effective-medium Monte Carlo description.

At 450~MeV, DIANA-Cal achieved a core energy resolution of about 12\%, comparable in magnitude to the sub-GeV resolutions reported for electromagnetic sampling calorimeters such as the ALICE EMCal and the KLOE calorimeter~\cite{ALICE:2008sph,Adinolfi:2002zx}. The measured resolution reflects the combined effects of energy-deposition fluctuations, photon statistics, light collection, cell-to-cell differences, electronics noise, and the properties of the incident beam. Shower leakage also contributes because of the limited size of the prototype. Increasing its transverse and longitudinal dimensions would improve shower containment and allow the resolution to be evaluated in a full-scale geometry.

The position scans provide complementary  information for the design of larger detectors. The transverse response of the central cell varied by approximately \(\pm2.5\%\) relative to its central value, indicating that the nine wavelength-shifting fibers distributed across the cell cross-section provide a uniform response over the scanned region.
The longitudinal scan quantified the dependence of light collection on the distance from the photosensor, providing a basis for optimising the optical design through options such as dual-ended readout, improved fiber placement, or shorter optical paths.

Taken together, the beam-test results indicate that the hybrid scintillator is a viable active medium for the development of full-scale, fully active electromagnetic calorimeters.

\section{Conclusions}

A \(3\times3\) calorimeter prototype based on hybrid scintillating cells was constructed and characterized with electron beams at the INFN Frascati Beam Test Facility. Each cell consists of LYSO crystal fragments embedded in an epoxy-resin matrix and is read out by nine wavelength-shifting fibers coupled to a SiPM.

A non-linear cell-by-cell calibration was derived by associating the measured response with the energy deposition predicted by a Geant4 simulation. After calibration, the reconstructed response was found to be compatible with a linear dependence on the beam energy between 40 and 450~MeV.

The relative energy resolution was measured from Gaussian fits to the central region of the selected single-electron spectra. Statistical uncertainties and systematic contributions associated with the fit interval and calibration parameters were propagated to the response and resolution measurements. The energy resolution achieved with this compact, non-optimized prototype is comparable in magnitude to that reported for conventional electromagnetic sampling calorimeters in the sub-GeV energy range. This result highlights the potential of hybrid scintillating materials as a competitive alternative to conventional sampling calorimeter technologies.

Dedicated position scans showed a longitudinal increase in response towards the photosensor, consistent with position-dependent light collection. Within the central transverse region of an individual cell, the measured response remained within approximately \(\pm3\%\) of the nominal central value, with a peak-to-peak variation of about 4\%.

These measurements demonstrate the feasibility of constructing and operating an active calorimetric detector based on recycled scintillating-crystal fragments embedded in an amorphous matrix. Future work will focus on improving optical uniformity, optimizing the crystal fraction and fabrication procedure, and building larger prototypes with improved electromagnetic shower containment. A comparison of cells fabricated with different LYSO fragment sizes at a fixed crystal volume fraction would help determine whether the granularity of the composite contributes to event-to-event fluctuations in the calorimeter response.

Further developments will also address the dynamic range of the readout system. Possible strategies include the use of SiPMs with a smaller microcell pitch or a larger active area, as well as the optimization of the optical coupling and front-end gain. These approaches will need to be evaluated against the requirements on light collection and photoelectron statistics, particularly at low deposited energies.

\section*{Acknowledgments}
We warmly thank Dr. L. Foggetta and Dr. E. Diociaiuti for their outstanding tailored beam setups and excellent scientific support. We gratefully acknowledge the DA$\phi$NE and LINAC operators for their outstanding support in maintaining high uptime during BTF injections.

This project was funded by the Italian National Institute for Nuclear Physics (INFN) through the 2024 CSN5 ``Grant Giovani" programme (Call No. 26724/2024).

\bibliography{sn-bibliography}

\end{document}